\documentclass[12pt]{article}
\usepackage[a4paper,margin=2.5cm]{geometry}
\usepackage[T1]{fontenc}
\usepackage[utf8]{inputenc}
\usepackage{lmodern}
\usepackage{textcomp}
\usepackage{amsmath,amssymb,amsthm,graphicx,booktabs,tikz,pgfplots,needspace}
\usepackage{setspace}
\usepackage[round]{natbib}
\pgfplotsset{compat=1.18}
\usepackage[hidelinks]{hyperref}

\usepackage{doi}

\usepackage{comment}

\theoremstyle{plain}
\newtheorem{theorem}{Theorem}
\newtheorem{proposition}{Proposition}
\newtheorem{lemma}{Lemma}

\title{What Do Lying Costs Accomplish? Strategic Communication under Bounded Reasoning%
}

\author{
Philipp Külpmann%
\thanks{Corresponding author. Institute of Economics,
Corvinus University of Budapest, Fővám tér 8,
1093 Budapest, Hungary, and Vienna Center for Experimental
Economics, University of Vienna, Oskar-Morgenstern-Platz 1,
1090 Vienna, Austria.
\href{mailto:philipp.kulpmann@uni-corvinus.hu}
{philipp.kulpmann@uni-corvinus.hu}.
ORCID: \href{https://orcid.org/0000-0003-3757-7172}
{0000-0003-3757-7172}.}
\and
Egon Olivér Vida%
\thanks{Corvinus University of Budapest, Fővám tér 8,
1093 Budapest, Hungary.}
}
\date{December 31, 2026}
\begin{document}
\maketitle
\begin{abstract}
Does making lying more costly encourage honesty and help receivers make better decisions?
We study a binary communication game in which an informed sender benefits from a receiver mistake and pays for every lie.
In perfect Bayesian Nash equilibrium, receivers become more willing to follow reports, exactly offsetting the higher cost of lying.
In our level-k benchmark, neither player adjusts.
In both cases, senders earn less, lie just as often, and induce just as many receiver mistakes.
In Poisson cognitive hierarchy, higher costs can deter some senders while the resulting increase in trust encourages others to lie.
We derive a sharp cutoff for the mean cognitive level, \(\tau_\star\approx5.27\), above which the additional lies can outnumber those deterred.
Below this cutoff, false reporting falls whenever any sender level changes behavior.
For mean cognitive levels up to five, we characterize when lying costs are entirely ineffective.
But even successful deterrence can hurt receivers.
For example, at a mean cognitive level of 2.2, the same cost increase reduces lying at two different priors, yet improves receiver accuracy at one and reduces it at the other.
Receivers who believe reports benefit from greater honesty, while those who anticipate deception and reverse reports benefit from lies.
\end{abstract}


\section{Introduction}\label{sec:introduction}
Suppose you have to choose between two options and ask someone who knows which one is right for you.
She benefits if you choose the wrong one, but she pays a cost whenever she lies.
Would you trust her more if lying became more costly?
If you did, you would also give her a greater incentive to lie.
How much of the deterrent effect of a higher lying cost survives this increase in trust?
And if she does lie less often, will you make better decisions?

We study these questions in a binary communication game.
An informed sender observes which of two states has occurred and reports one of them to a receiver.
The receiver knows how likely each state is and wants to identify the true state.
The sender benefits from a receiver mistake and pays a cost whenever her report is false.
We compare positive lying costs below the sender's gain from a receiver mistake.

Experimental evidence suggests that making lies more costly can encourage honesty even when senders have only two reports available.
In an investment experiment, \citet{khalmetskiRockenbachWerner2017} find that introducing a fine for lying increases truth-telling when informed senders must report either favorable or unfavorable investment conditions.
Their fine applies only if the receiver invests.
In our game, the sender pays for a false report regardless of how the receiver responds.

What does a higher lying cost accomplish in equilibrium?
In every perfect Bayesian Nash equilibrium (PBNE), senders lie just as often and receivers make just as many mistakes as they did at the lower cost.
The sender's expected payoff falls by the additional cost she pays on the same fraction of reports.

The reason is that receivers become more willing to follow reports as lying becomes more costly.
Suppose one state is less likely than the other.
The receiver always follows a report naming the more likely state.
Whether the sender can gain from lying therefore depends on how often the receiver follows a report naming the less likely state.
If he never follows it, he always chooses the more likely state and the sender cannot influence his decision.
If he always follows it, the sender can induce a mistake with certainty by lying.

In equilibrium, the receiver follows a report naming the less likely state with probability equal to the cost of lying divided by the sender's gain from a receiver mistake.
Doubling the cost doubles this probability.
The greater chance of successfully misleading the receiver exactly offsets the higher cost, leaving the sender indifferent between truth and lying in either state.
Across all equilibria, the frequency of lies equals the prior probability of the less likely state.
The receiver achieves the same accuracy as if he always chose the more likely state.

Does bounded strategic reasoning give lying costs a greater role?
We compare two models in which players differ in how many steps of reasoning they undertake.
Both start with a level-0 sender who tells the truth and a level-0 receiver who believes what she says.
They differ in whom more sophisticated players expect to face.

In our level-k benchmark, each player best responds to an opponent exactly one level below.
A sender who expects the receiver to believe her obtains the full gain from a receiver mistake by lying.
A sender who expects him to reverse her report obtains that gain by telling the truth.
Neither sender changes her behavior as the cost rises within the range we consider.
Once again, the frequency of lies and receiver accuracy remain unchanged.
This time, however, neither player adjusts.

In Poisson cognitive hierarchy (CH), each positive-level player best responds to a mixture of less sophisticated opponents.
Consider a sender who expects some receivers to believe her and the rest to ignore her report.
Only a believing receiver changes his action when she lies.
If the sender expects half the receivers to believe her, she is willing to pay up to half her gain from a receiver mistake to lie.
A sender who expects every receiver to believe her is willing to pay twice as much.
The same cost increase can therefore deter one sender while leaving another willing to lie.

Deterring some senders can make others more willing to lie.
A receiver who anticipates greater honesty may begin to follow reports he previously ignored.
A sender who anticipates this change has more to gain from lying.
Can the additional lies outnumber those initially deterred?

The answer depends on how many senders reason far enough ahead to benefit from the increase in trust.
Suppose sender level \(j\) is the first to lie less often when the cost rises.
Receiver level \(j+1\) is the first who can anticipate this change.
Sender level \(j+1\), however, reasons only about receivers up to level \(j\), none of whom has changed his behavior.
Only senders at level \(j+2\) and above can expect a lie to succeed more often.
It therefore takes at least two further steps of reasoning for increased trust to encourage additional lying.

We derive a sharp cutoff for the mean cognitive level, \(\tau_\star\approx5.27\).
Below this cutoff, the senders who increase their lying carry too little population weight to offset the initial reduction.
At every prior, a higher cost then reduces aggregate false reporting whenever any sender level changes its behavior.
At the cutoff, the two effects can exactly cancel.
Just above it, a higher cost can increase false reporting.
For comparison, across 60 games, \citet{camerer2004} report a median estimate of the mean cognitive level of 1.55 and an interquartile range of 0.98 to 2.21, far below the cutoff of $5.27$.

When can lying costs actually deter lying?
A particular cost increase may leave every sender willing to tell exactly the same lies as before.
At some priors, even raising the cost arbitrarily close to the sender's full gain from a receiver mistake leaves the frequency of lies unchanged.
For each mean cognitive level \(0<\tau\le5\), we characterize the priors at which some increase in the cost reduces false reporting.

Two different patterns of behavior can make lying costs ineffective throughout the entire cost range.
In one case, every receiver believes the report, so every positive-level sender lies even at the highest costs we consider.
In the other, enough receivers reverse the report to make truth-telling optimal from sender level 3 onward even at arbitrarily small positive costs.
The only senders who lie are those at levels 1 and 2, both of whom expect to face believers with certainty.
In the first case, every positive-level sender has the largest possible incentive to lie.
In the second, those with weaker incentives have already chosen to tell the truth.

These results suggest a way to distinguish the three models experimentally.
A reduction in lying following a cost increase distinguishes CH from both benchmarks.
An unchanged frequency of lies is consistent with all three models.
What would we learn by asking receivers how they would act after each possible report?
In every positive-cost PBNE, a higher cost makes the receiver's action more responsive to the report.
In level-k, receiver behavior stays fixed.
The same holds in CH below \(\tau_\star\) whenever the frequency of lies remains unchanged.
Eliciting receiver choices after both possible reports allows this comparison even when one report never occurs in equilibrium.

Does successful deterrence help receivers make better decisions?
A receiver who believes a report benefits from greater honesty.
A receiver who expects deception and does the opposite of what the sender says benefits from a lie.
A receiver who ignores the report is unaffected.
How much receivers gain or lose from greater honesty therefore depends on how they use the information they receive.

The prior alone can reverse the effect of deterrence on receiver accuracy.
At a mean cognitive level of 2.2, we show that the same cost increase reduces lying at two different priors, yet improves receiver accuracy at one and reduces it at the other.
This occurs even when every positive-level player has a strict best response and receiver behavior remains unchanged across costs.

Finally, how does greater sophistication affect the relationship between bounded reasoning and equilibrium?
As the mean cognitive level increases, CH false reporting and receiver accuracy converge to their PBNE values at any fixed positive cost, uniformly over priors.
In the level-k benchmark with the same Poisson population weights, both outcomes approach one-half, agreeing with PBNE only when the states are equally likely.
Now hold sophistication fixed and make one state so likely that the receiver could almost always be right by ignoring the report.
Receivers at levels 0 and 1 still follow it.
Their willingness to believe sustains lying, and every match between one of these receivers and a lying sender produces a mistake.
The resulting accuracy loss persists even as the prior probability of one state approaches one.

Section~\ref{sec:literature} relates the analysis to strategic communication and bounded reasoning.
Section~\ref{sec:model} defines the game, and Section~\ref{sec:pbne} characterizes its PBNE.
Section~\ref{sec:ch} develops the CH analysis and compares its predictions with level-k.
Section~\ref{sec:discussion} concludes.
The appendix and online appendix contain the proofs.

\section{Related literature}\label{sec:literature}

Strategic communication with conflicting preferences has long been studied under equilibrium reasoning \citep{crawfordSobel1982}. We study a binary identification problem in which the informed sender benefits from a receiver mistake and pays for a false report. The comparison between equilibrium and bounded reasoning concerns how receivers interpret such reports and how their responses affect the sender's willingness to lie.

Literal falsity differs from successful deception or receiver welfare \citep{sobel2020}: a false report may be ignored or inverted, while a truthful report may mislead a receiver who expects deception.
Some senders tell the truth expecting the receiver to do the opposite \citep{Sutter2009}.
The same expectation can reflect pessimism about being trusted \citep{BPB2024}.
We can measure false reporting directly without inferring deceptive intent.
\citet{peetersVorsatzWalzl2015} study truth-telling and elicited beliefs in a binary antagonistic reporting game and compare behavior with lying-cost predictions. Their setting connects the decision to report falsely with the sender's assessment of how the receiver will respond.

In an equal-prior binary game without sanctions, \citet{PVW2013} show that at positive precision their logit agent quantal response equilibrium predicts strictly more truth-telling and trust as lying costs rise. In our CH model a higher cost can leave reporting flat or even increase lying.

Experiments also show why it matters to observe both sides.
Allowing receivers to reward senders increased trust without a significant change in truth-telling \citep{PVW2008}.
In one payoff scenario, \citet{BBG2014} find that a $50\%$ chance of disclosing the sender's incentives after play reduced deception without a significant increase in message acceptance.

\citet{khalmetskiRockenbachWerner2017} experimentally compare communication with and without fines for false reports, imposed when the receiver invests. When informed senders have only two reports available, the sanction increases truth-telling. When they can instead pretend to be uninformed, the sanction induces substitution toward evasive lying and leaves truth-telling unchanged. Their investment-contingent fine and evasion option differ from our common cost per false report. The evidence motivates the distinction between effective deterrence and flat aggregate reporting; our model derives that distinction from reasoning about receiver responses within a fixed binary message space.

Lying costs and credulous receivers interact in costly communication \citep{kartikOttavianiSquintani2007,kartik2009}. In \citet{kartik2009}, a higher report-distance cost expands separation and refines the receiver's information partition in the specified pure-equilibrium class.
\citet{hodlerLoertscherRohner2014} find that, over a range of low costs, receivers change how often they accept reports while senders lie just as often.
In \citet{vaccari2023}, higher sender-paid misreporting costs can induce candidate policy divergence, creating conflict and literally false pooled reports where lower costs sustain policy convergence and truthful reporting. This mechanism combines endogenous policies with Bayesian equilibrium and a distance-scaled reporting cost.
In the decreasing mimicking equilibrium of \citet{sadakaneTam2026} under a uniform prior, the share of lies first rises and then falls as the receiver's inspection cost increases. Here the
sender pays for each lie. We ask how far the mean reasoning level can rise before a higher cost can generate more lies at some prior.

\citet{crawford2003} studies strategic misrepresentation in a two-player perturbed matching-pennies game. The sender first sends a costless message about an intended action; sender and receiver then choose their actions simultaneously. His boundedly rational decision rules start with a truthful sender and a receiver who believes. A sender responding to belief lies, a receiver anticipating lies reverses the message, and a sender anticipating reversal tells the truth. The same truth/lie and believe/reverse logic drives our level-k benchmark. Crawford advances the reasoning steps by alternating between roles, whereas our common level index makes both roles respond to the preceding opponent level.

Crawford's sender chooses the subsequent action about which she communicates; our sender reports a private state already drawn by Nature. His payoff asymmetry favors one successful action; our state-contingent payoff gaps are symmetric, and the state prior is exogenous. Crawford combines boundedly rational types with sophisticated players who predict their behavior and play a sequential equilibrium among themselves.
In our game, senders at different levels face the same cost but disagree about how likely a lie is to work.

\citet{kawagoeTakizawa2009} compare level-k play and equilibrium refinements in private-information cheap talk.
\citet{cai2006overcommunication} study overcommunication using behavioral types and quantal responses, while \citet{wang2010pinocchio} connect sender behavior and information search to level-k reasoning. These studies concern boundedly rational communication; our comparison concerns how a common false-report cost changes aggregate reporting in a fixed binary antagonistic game.
Standard CH assigns Poisson population weights and conditions positive levels on lower-level opponents \citep{camerer2004}.
Excluding opponents at one's own level is what gives the feedback in our game its two-level delay.
The inclusive hierarchy of \citet{KO2021} allows players to assign positive probability to opponents at their own level.
This mixture matters in communication: a higher sender can expect some receivers to follow literal meaning and others to anticipate deception.
\citet{wood2022} combines Poisson CH, literal meaning, and heterogeneous honesty preferences in a richer message environment. We hold the sender's cost common across levels, allowing differences in perceived receiver behavior to determine which senders respond to a cost increase.

The empirical comparison in \citet{kulpmannKuzmics2022} supports using CH as a candidate model of one-shot behavior. They calibrate theories on other games and subjects and compare their predictions out of treatment. Their CH specification with risk aversion is the best overall compromise, while quantal CH with risk aversion leads in the asymmetric own-payoff matching-pennies positions and in hawk-dove games. No theory leads in every treatment. Our analysis examines the cost implications of the stated CH best-response rule and its truthful and believing anchors.

\citet{camerer2004} establish CH convergence to a pure Nash equilibrium reached by finitely many weak-dominance deletions. The present positive-cost game requires receiver mixing in PBNE and is not dominance solvable, so that argument does not establish its outcome limit.
\citet{linPalfrey2024} study updating over levels in extensive-form games; their result eliminating histories that require strictly dominated actions in finite perfect-information games is a different conclusion. We prove convergence of aggregate reporting and matched accuracy in the private-state game directly from the cumulative CH responses.

\section{The game}\label{sec:model}
Nature draws a state \(\theta\in\{a,b\}\). The sender (she) observes it and must send a report \(m\in\{a,b\}\); silence is unavailable. The receiver (he) sees her report and chooses \(x\in\{a,b\}\), without seeing the state. Let
\[
\Pr(\theta=a)=p\in(0,1/2],\qquad \Pr(\theta=b)=1-p.
\]
The labels are without loss of generality: exchanging \(a\) and \(b\) leaves the game and every result unchanged because the state-contingent payoff gaps and false-report cost are identical. For \(p<1/2\), \(b\) is the prior-favored state. At \(p=1/2\), neither state is ex-ante more likely.

The receiver gets \(\Delta_R>0\) if \(x=\theta\) and zero otherwise. The sender gets \(\Delta_S>0\) if \(x\ne\theta\) and zero otherwise, and pays \(c\) whenever \(m\ne\theta\), regardless of the receiver's action:
\begin{equation}\label{eq:payoffs}
\begin{aligned}
 u_R&=\Delta_R\mathbf 1\{x=\theta\}, &
 u_S&=\Delta_S\mathbf 1\{x\ne\theta\}-c\mathbf 1\{m\ne\theta\},\\
 0\le c&<\Delta_S, &
 \kappa&=\frac{c}{\Delta_S}\in[0,1).
\end{aligned}
\end{equation}
The cost \(c\) can represent the sender's aversion to lying. 
To measure lying aversion, \citet{GRS2013} make the sender's monetary payoff depend only on her report. Even when the receiver's action leaves that payoff unchanged, distributional preferences can help explain why senders lie \citep{CFGM2025}.
Here all sender levels face the same cost. What varies is how they expect receivers to respond to a false report.
The normalized cost \(\kappa\) measures \(c\) as a fraction of the sender's gain from a receiver mistake.
The range \(c<\Delta_S\) allows lying to be a strict best response. If \(c>\Delta_S\), its cost exceeds the largest possible gain from changing the receiver's action, so she strictly prefers truth whatever his response. At \(c=\Delta_S\), lying can at most tie with truth.

A pure sender plan maps both states into reports: \(H=(a,b)\) is truthful, \(D=(b,a)\) is false in both states, and \(P_a=(a,a),P_b=(b,b)\) are constant-report plans. A receiver plan maps reports into actions: \(B=(a,b)\) believes, \(S=(b,a)\) reverses, and \(C_a=(a,a),C_b=(b,b)\) choose a constant action. Behavioral strategies can mix over these plans. Write \(\alpha_j=\Pr(m=j\mid\theta=j)\) and \(\gamma_j=\Pr(x=j\mid m=j)\) for \(j=a,b\). \(L\) denotes the aggregate frequency of \emph{false reports} and \(A\) the receiver's probability of selecting the true state.

\section{PBNE benchmark}\label{sec:pbne}
For \(0<\kappa<1\), equilibrium receiver responses keep both sender types indifferent between a true and a false report. This admits pooling, mixing, and partially informative reports, while fixing the aggregate outcomes.

Let \(U_R=\mathbb E[u_R]\) and \(U_S=\mathbb E[u_S]\) denote the receiver's and sender's ex ante expected payoffs.
\begin{proposition}[PBNE outcomes]\label{prop:pbne}
For \(0<\kappa<1\), every PBNE has
\begin{equation}\label{eq:pbne-outcomes}
 L_{\mathrm{PBNE}}=p,\qquad A_{\mathrm{PBNE}}=1-p,\qquad
 U_R^{\mathrm{PBNE}}=\Delta_R(1-p),\qquad
 U_S^{\mathrm{PBNE}}=(\Delta_S-c)p.
\end{equation}
For \(p<1/2\), all equilibria are indexed by \(t\in[0,1]\):
\begin{equation}\label{eq:pbne-unequal}
 \alpha_a=t,\quad \alpha_b=1-\frac{p}{1-p}t,\quad
 \gamma_a=\kappa,\quad\gamma_b=1,\quad
 \mu=\frac12,\quad \beta=\frac{p(1-t)}{1-2pt},
\end{equation}
where \(\mu=\Pr(a\mid m=a)\), \(\beta=\Pr(a\mid m=b)\). At \(t=0\), report \(a\) is unused and \(\mu=1/2\) is its supporting off-path belief.\\
For \(p=1/2\), more equilibria emerge. All equilibria are indexed by \(t\in[0,1]\), \(v\in[\kappa,1]\):
\begin{equation}\label{eq:pbne-equal}
 \alpha_a=t,\quad\alpha_b=1-t,\quad
 \gamma_a=v,\quad\gamma_b=1+\kappa-v.
\end{equation}
Both posteriors are \(1/2\) when used. At \(t=1\), the unused-report posterior \(\beta\) may lie in \([0,1/2]\) if \(v=\kappa\), and must equal \(1/2\) otherwise. At \(t=0\), the unused-report posterior \(\mu\) may lie in \([1/2,1]\) if \(v=1\), and must equal \(1/2\) otherwise.
\end{proposition}
Appendix~\ref{app:pbne} proves Proposition~\ref{prop:pbne} and shows the off-path conditions.

For unequal priors, \(t=0\) pools on the favored report \(b\), while \(t>0\) conveys information. A used report \(a\) raises his posterior probability of state \(a\) to exactly \(1/2\), leaving him indifferent between actions; report \(b\) leaves him strictly preferring action \(b\). He therefore mixes after \(a\) and chooses \(b\) after \(b\). His mixing keeps both sender types indifferent, and her reports never make action \(a\) strictly better than \(b\). Information can change his action but does not raise his expected accuracy above \(1-p\). At equal priors, every used report is uninformative. A refinement selecting a nonempty subset of these PBNE preserves \eqref{eq:pbne-outcomes}; it may alter strategies or beliefs.

At \(c=0\), the equilibrium set widens. The receiver chooses the prior-favored action after both reports when \(p<1/2\); receiver accuracy remains \(1-p\), while false-report frequencies fill \([p,1-p]\). At \(p=1/2\), both outcomes equal \(1/2\).\footnote{For \(p=1/2\) and \(c=0\), our game is strategically equivalent, up to payoff normalization, to the benchmark sender--receiver game studied by \citet{sanchezPagesVorsatz2007}.} Appendix~\ref{app:pbne} gives the complete strategy and off-path-belief conditions at this boundary.

Thus, at any fixed \(0<c<\Delta_S\), all PBNE yield the same false reporting, receiver accuracy, and expected payoffs. Across positive costs, the two outcomes remain \(L=p\) and \(A=1-p\), determined entirely by the prior. Only the sender's payoff changes with the cost.

\section{Cognitive hierarchy}\label{sec:ch}
We use the Poisson CH as proposed by \citet{camerer2004}: each positive level best responds to a mixture of less sophisticated opponents.
Each role has a cognitive level \(k=0,1,\ldots\) with population share
\begin{equation}\label{eq:poisson}
 f_k(\tau)=e^{-\tau}\frac{\tau^k}{k!},\qquad \tau>0,\qquad \sum_{k=0}^{\infty}f_k=1.
\end{equation}
The level-0 sender plays \(H\) and the level-0 receiver plays \(B\). These are the behavioral anchors. At level \(k\ge1\), a player best responds to an opponent drawn from levels \(0,\ldots,k-1\), with conditional probabilities \(f_\ell/F_{k-1}\), where \(F_{k-1}=\sum_{\ell<k}f_\ell\). The population weights in \eqref{eq:poisson} sum to one; CH beliefs use the separate lower-level normalization \(F_{k-1}\). After observing a report, a receiver also updates jointly over the state and the lower sender levels.

All sender and receiver plans defined in Section~\ref{sec:model} remain available. A level chooses a pure best-response plan when it is unique, and mixes uniformly over its tied best-response plans.

Senders 1 and 2 lie and receiver 1 believes for every maintained parameter value. Receiver 2 is the first whose response depends on the prior and population sophistication, and sender 3 is the first whose response can depend on the lying cost. Throughout the CH comparisons, assume \(0<\kappa<1\), and write \(a_j=\tau^j/j!\) and \(P_j=\sum_{i=0}^j a_i\).

Level 1 faces only the anchors. The sender lies because a believing receiver rewards a false report by \(\Delta_S\), exceeding its cost. The receiver believes because a truthful sender's report identifies the state. At level 2, the sender still faces only believers, so she lies strictly. The receiver now sees a mixture of truthful sender 0 and deceptive sender 1, with honesty
\[
 h_2=\frac{1}{1+\tau}.
\]
For an unequal prior he believes above \(1-p\), ignores the report between \(p\) and \(1-p\), and reverses below \(p\), with half mixtures at the thresholds. The response depends on both how common deceptive level 1 is and how informative the prior already is.

Receiver 3 faces truthful sender 0 and deceptive senders 1--2, so
\[
 h_3=\frac1{P_2}<h_2.
\]
He applies the same posterior thresholds. Sender 3, however, responds to receiver 2 as well as the two believing anchors:
\begin{equation}\label{eq:level3}
    G_3=\frac{1+\tau+a_2z_2}{P_2}.
\end{equation}
Here \(z_2=1,-1,0\) for a believing, reversing, or constant-action receiver, respectively; at a receiver tie it is the corresponding average. At \(p=1/2\), a receiver with honesty \(1/2\) mixes over all four plans and has \(z_2=0\). Sender 3 lies, half-lies, or tells the truth according as this threshold is above, equal to, or below \(\kappa\). In particular, reversal can make her gross return nonpositive: \(1+\tau-a_2\le0\) exactly when \(\tau\ge1+\sqrt3\). A change in sender 3 then first reaches receiver 4 and sender 5. This two-level delay underlies Theorem~\ref{thm:cost}.

Let \(\alpha_{j,k}\) and \(\gamma_{j,k}\) be the typewise probabilities for level \(k\). The symmetry of the payoff and level anchors yields \(\alpha_{a,k}=\alpha_{b,k}=: \alpha_k\), including at ties. The fraction of false reports is
\begin{equation}\label{eq:D}
 L=\sum_{k=0}^{\infty}f_k(1-\alpha_k),\qquad
 f_1+f_2\le L\le1-f_0\quad(0\le\kappa<1).
\end{equation}

For realized outcomes, sender and receiver levels are drawn independently from the same Poisson population, independently of the state. If \(b,s,C\) are the population shares of believing, reversing, and constant-action receiver plans, respectively, including fractional shares at ties, then
\begin{equation}\label{eq:accuracy}
 A=(1-L)b+Ls+(1-p)C,\qquad b+s+C=1,
 \quad U_R=\Delta_R A,\quad U_S=\Delta_S(1-A)-cL.
\end{equation}
At \(p=1/2\), tied constant-action plans may both occur; the last term in \(A\) is still their combined share times \(1/2\). Equation~\eqref{eq:accuracy} separates a report's literal falsity from the receiver's success and from payoffs.

Write \(\ell_j=1-\alpha_j\). The recursion has a compact representation. Define the perceived honesty of lower-level senders and the response balance of lower-level receivers by
\begin{equation}\label{eq:hG}
 h_k=\frac{\sum_{\ell<k}f_\ell\alpha_\ell}{F_{k-1}},\qquad
 z_\ell=\gamma_{a,\ell}+\gamma_{b,\ell}-1,\qquad
 G_k=\frac{\sum_{\ell<k}f_\ell z_\ell}{F_{k-1}}.
\end{equation}
For a pure believer \(z=1\), for a reverser \(z=-1\), and for either constant-action plan \(z=0\). A tied mixture contributes its average. This balance is the sender's gross advantage, in units of \(\Delta_S\), from lying rather than telling the truth.

Belief makes a lie more likely to mislead, reversal makes it less likely, and a constant action removes the report from the receiver's decision. The prior changes the band in which ignoring the report is optimal. The parameter \(\tau\) changes both the population weights and each positive level's perceived lower-level mix. These responses determine how a cost change propagates through the hierarchy. Appendix~\ref{app:recursion} derives Lemma~\ref{lem:response}.

\begin{lemma}[Structural CH best responses]\label{lem:response}
For \(p<1/2\), a level-\(k\) receiver believes if \(h_k>1-p\), reverses if \(h_k<p\), and chooses constant action \(b\) if \(p<h_k<1-p\). A level-\(k\) sender lies in both states if \(G_k>\kappa\) and tells the truth in both states if \(G_k<\kappa\). At equality the stipulated rule mixes uniformly over all best-response plans. In particular, at \(G_k=\kappa\) all four sender plans tie, giving false-report probability \(1/2\) in either state. At \(p=1/2\), the receiver uses the same believe/reverse comparison around \(1/2\); at \(h_k=1/2\) all four receiver plans tie.
\end{lemma}

\subsection{Cost monotonicity}\label{sec:ch-cost}
In CH, a higher cost can cross a sender level's lying threshold and make her truthful. The ensuing change in reports can make later receivers more willing to believe and restore incentives for still later senders to lie. Can these additional lies outnumber the lies deterred?

\begin{theorem}[Cost-monotonicity range]\label{thm:cost}
Let \(\tau_\star\) be the unique positive solution of \eqref{eq:frontier} below.
\begin{enumerate}
\item (Weak monotonicity of false reporting) For every \(0<p\le1/2\), \(0<\kappa_1<\kappa_2<1\), and \(0<\tau\le \tau_\star\),
\[
 L(p,\kappa_2,\tau)\le L(p,\kappa_1,\tau).
\]
\item (Strictness) For \(0<\tau<\tau_\star\), the inequality is strict if and only if the sender paths differ at some finite level. At \(\tau=\tau_\star\), different paths can have equal reporting.
\item (Tightness) For every \(T>\tau_\star\), some \(\tau\in(\tau_\star,T]\), admissible prior, and positive cost pair give a strict increase of false reporting in $\kappa$.
\end{enumerate}
\end{theorem}
The threshold \(\tau_\star\) is approximately \(5.2696\).\footnote{The Poisson parameter \(\tau\) is the population mean cognitive level, so \(\tau=5\) means an average of five reasoning steps. \citet{camerer2004} suggest \(\tau=1.5\) as a calibration across games and report a beauty-contest estimate of \(3.7\) for game theorists. In Internet service providers' technology adoption, \citet{goldfarbYang2009} estimate an average  \(\tau=2.67\) for ISP managers. \citet{wrightLeytonBrown2017} provide a meta-analysis across ten experimental datasets: their pooled-data posterior for standard Poisson CH is concentrated below one.}
The estimates just cited all lie below \(\tau_\star\), but none measures reasoning in this reporting game.
Whether fewer lies improve accuracy depends on how receivers use reports, as \eqref{eq:accuracy} shows.

At the cutoff, a higher cost can change who lies without changing how often a lie is told. On the two paths in Appendix~\ref{app:sharpness}, the first change is at sender level 5, where the probability of lying falls from one to one-half. Senders 6--8 lie at both costs. From level 9 on, every sender tells the truth at the lower cost and lies at the higher cost. Thus \(\tau_\star\) is the positive Poisson mean at which the share of levels 9 and above equals half the share of level 5,
\begin{equation}\label{eq:frontier}
 1-F_8(\tau_\star)=\frac{f_5(\tau_\star)}2.
\end{equation}
Just above \(\tau_\star\), the additional lies outweigh the initial reduction. Appendix~\ref{app:cost} gives the argument for Theorem~\ref{thm:cost}.
The online appendix supplies the case analysis and polynomial bounds.
The online appendix also establishes that a higher cost can increase false reporting even when every positive-level player has a strict best response.

\subsection{Effective increases and flat reporting}\label{sec:responsiveness}
Part 2 of Theorem~\ref{thm:cost} makes any change in sender behavior sufficient for a strict aggregate reduction when \(\tau<\tau_\star\). The next result identifies the priors and population distributions for which some positive cost increase changes behavior. Define
\[
 H(x)=\begin{cases}0,&x<0,\\1/2,&x=0,\\1,&x>0,\end{cases}
 \qquad W(q)=\sum_{k\ge3}f_kH(F_{k-1}-q),
\]

\begin{equation}\label{eq:Zbar}
\begin{aligned}
 d&=f_1+f_2,\\
 \overline Z&=2(f_0+f_1)-1+W\left(\frac d{1-p}\right)+W\left(\frac d p\right).
\end{aligned}
\end{equation}
Here \(h_2=1/(1+\tau)\) is receiver 2's perceived honesty, defined above, and \(d\) is the mass of senders 1--2 who always lie. Each \(W\) is evaluated by one Poisson cumulative cutoff. It is zero for \(q\ge1\). Otherwise let \(j=\min\{k\ge3:F_{k-1}\ge q\}\). Then \(W(q)=1-F_{j-1}\) at a strict crossing and \(W(q)=1-F_j+f_j/2\) at equality.

\begin{proposition}[Existence of an effective cost increase]\label{prop:responsive}
For \(0<p\le1/2\) and \(0<\tau\le5\), there exist \(0<\kappa_1<\kappa_2<1\) with \(L(p,\kappa_2,\tau)<L(p,\kappa_1,\tau)\) if and only if the applicable condition holds:
\[
\begin{array}{ll}
 0<\tau<1+\sqrt3: & p<1-f_0;\\
 1+\sqrt3\le\tau\le5,\ p\le h_2: & \text{always};\\
 1+\sqrt3\le\tau\le5,\ p>h_2: & \overline Z>0.
\end{array}
\]
At low sophistication (first row), \(p\ge1-f_0\) gives \(L=1-f_0\) at every positive cost. At higher sophistication with strict reversal by receiver 2 (third row), \(\overline Z\le0\), including equality, gives \(L=d\) at every positive cost. The boundary \(p=h_2\) is responsive throughout \(1+\sqrt3\le\tau\le5\).
\end{proposition}

The first flat region is characterized by \emph{universal belief}. Every positive-level sender lies, even when the cost approaches one. This region requires \(1-f_0\le p\le1/2\), hence \(\tau\le\ln 2\). In the other flat region, reversals sustain \emph{truth from sender level 3 onward}. To test the second possibility, consider the baseline where only senders 1--2 lie. Each receiver above level 3 expects more honesty than the previous one. On this path, \(\overline Z\) is the share of believers minus the share of reversers. If \(\overline Z\le0\), only senders 1 and 2 lie at every positive cost. If \(\overline Z>0\), some later sender also lies when the cost is low enough. At high enough costs, only senders 1 and 2 lie.
Appendix~\ref{app:responsive} proves the characterization, including the prior boundary where sender 3 is unresponsive but a later sender changes.

\begin{figure}[htbp]
\centering
\caption{Cost responsiveness across population sophistication and priors.}\label{fig:responsive-map}
\input{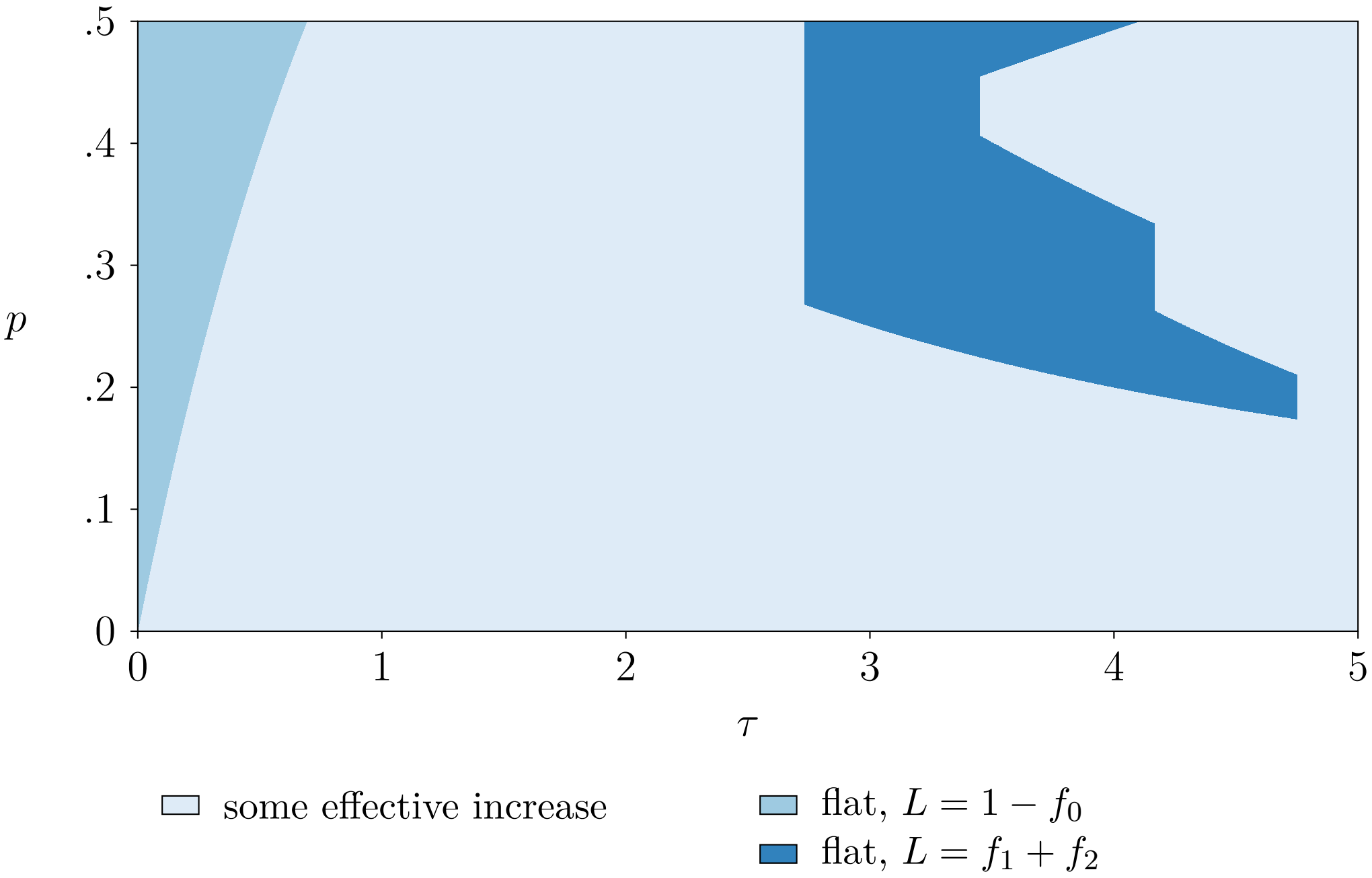}
\begin{minipage}{0.95\linewidth}
\small\textit{Notes:} The domain is \(0<\tau\le5\), \(0<p\le1/2\). The classification is evaluated at the centres of a \(\responsiveTauCells\times\responsivePriorCells\) grid; cell edges approximate the regional boundaries. Light blue cells admit some \(0<\kappa_1<\kappa_2<1\) with \(L(\kappa_2)<L(\kappa_1)\); medium and dark blue cells have the indicated constant reporting at every positive cost. Exact boundary membership follows Proposition~\ref{prop:responsive}: below \(1+\sqrt3\), \(p=1-f_0\) is flat; at and above \(1+\sqrt3\), \(p=h_2\) is responsive and, for \(p>h_2\), \(\overline Z=0\) is flat.
\end{minipage}
\end{figure}

Figure~\ref{fig:responsive-map} displays the characterization across \(\tau\) and \(p\). The medium and dark blue regions distinguish the flat outcomes; the light blue region admits some cost increase that strictly reduces false reporting.

Responsive priors need not form one interval. To see this in Figure~\ref{fig:responsive-map}, follow a vertical line near \(\tau=4\) as the prior increases. It passes from a light blue responsive region through a dark blue flat region, then enters a second responsive region before returning to flat reporting near \(p=1/2\). Thus an intermediate prior can leave reporting unchanged at every positive cost even though both smaller and larger priors admit an effective cost increase.

Even at a responsive prior, a particular cost increase can leave reporting unchanged. For \(\tau<\tau_\star\), Theorem~\ref{thm:cost} implies that reporting falls if and only if some sender's gross gain \(G_j\) at the lower cost lies in \([\kappa_1,\kappa_2]\). At the first such level, the sender faces the same mix of receiver responses at both costs and lies less often at the higher cost. The endpoints count because she mixes at one cost and plays a pure plan at the other. Entire cost intervals can nevertheless be flat. For example, whenever \(p\le f_0\),
\begin{equation}\label{eq:plateau}
 L=1-f_0\qquad\text{for every }0<\kappa\le f_0+f_1.
\end{equation}
The truthful anchor prevents reversal, and the two believing receiver levels sustain lying throughout this interval. Some such priors admit an effective increase at a higher cost. Appendix~\ref{app:responsive} proves \eqref{eq:plateau}. Its fixed behavior still leaves the sender paying the higher direct cost on every false report.

\subsection{Aggregate convergence to PBNE}\label{sec:convergence}
\citet{camerer2004} establish convergence to a pure Nash equilibrium reached by finitely many weak-dominance deletions. That argument does not cover the present game, whose positive-cost PBNE requires receiver mixing. Here the cumulative feedback between reports and responses yields convergence of false reporting and receiver accuracy to the PBNE outcomes.

\begin{proposition}[Convergence towards the PBNE]\label{prop:convergence}
For every \(0<\eta<1/2\), uniformly over
\(0<p\le1/2\) and \(\eta\le\kappa\le1-\eta\),
\[
 \lim_{\tau\to\infty}L(p,\kappa,\tau)=p,\qquad
 \lim_{\tau\to\infty}A(p,\kappa,\tau)=1-p.
\]
\end{proposition}
Believing the report and always choosing \(b\) give the same accuracy, \(1-p\), when the fraction of false reports is \(p\). A receiver who expects a smaller fraction of false reports believes, rewarding a lie. One who expects a larger fraction ignores or reverses the report. In CH these expectations depend on the entire lower-level mix (see Section~\ref{sec:levelk} for the level-k comparison). Uniformity allows the prior to approach zero as the population becomes more sophisticated, provided the cost stays bounded away from zero and one. Appendix~\ref{app:convergence} proves Proposition~\ref{prop:convergence}. Appendix~\ref{app:quantitative} gives a bound at finite sophistication.

At a fixed unequal prior, the proof also identifies the limiting population responses: $b\to\kappa$, $s\to0$, and $C\to1-\kappa$, while the probability of truth in either state tends to $1-p$. Thus the population behavioral strategies approach the PBNE in \eqref{eq:pbne-unequal} with $t=1-p$. Across these limits, a higher lying cost shifts receiver behavior from ignoring the report toward belief, keeping senders indifferent without changing aggregate false reporting.

Table~\ref{tab:convergence-example} illustrates how differently the two outcomes can approach equilibrium.
Even at $\tau=1000$, senders lie more often than they tell the truth, yet receivers choose correctly almost as often as in equilibrium.
The reason is that approximately 91\% of receivers ignore the report and choose the more likely state.
Their accuracy is unaffected by how frequently senders lie.

\begin{table}[htbp]
\centering
\caption{CH and PBNE outcomes at finite sophistication.}\label{tab:convergence-example}
\begin{tabular}{lrr}
\toprule
Outcome & CH & PBNE\\
\midrule
False reporting \(L\) & 0.609 & 0.250\\
Receiver accuracy \(A\) & 0.721 & 0.750\\
\bottomrule
\end{tabular}
\begin{minipage}{0.9\linewidth}
\small\textit{Notes:} \(p=.25\), \(\kappa=.05\), and \(\tau=1000\). CH values are rounded to three decimals and were reproduced with 80-digit arithmetic. The cutoff \(K=1480\) leaves omitted Poisson mass below \(6.42\times10^{-46}\). Computational details are provided in the replication package.
\end{minipage}
\end{table}

\subsection{Prior concentration and the benefits of deterrence}\label{sec:concentrated}

Suppose one state becomes so likely that the receiver can almost always be right by ignoring the report.
What incentive does the sender still have to lie?
In equilibrium, both the frequency of lies and the probability of a receiver mistake approach zero as the prior concentrates.
In CH, receivers at levels 0 and 1 continue to believe the report however unlikely the reported state is.
Their willingness to believe sustains lying even when every more sophisticated receiver ignores the report.

\begin{proposition}[Persistent gaps under prior concentration]\label{prop:concentrated}
Fix finite \(\tau>0\) and \(0<\kappa<1\).
Put \(b_0=f_0+f_1\), \(g_k=b_0/F_{k-1}\) for \(k\ge3\), and
\[
 L_0=f_1+f_2+\sum_{k\ge3}f_k\left[\mathbf1\{\kappa<g_k\}+\tfrac12\mathbf1\{\kappa=g_k\}\right].
\]
For every \(0<p\le\min\{f_0,f_1\}\), including the upper boundary,
\[
 L=L_0,\qquad A=1-p+b_0(p-L_0).
\]
Consequently, as \(p\downarrow0\) at fixed \(\tau,\kappa\),
\[
 L\longrightarrow L_0\ge f_1+f_2>0,\qquad
 A\longrightarrow 1-b_0L_0<1.
\]
If \(\kappa\le b_0\), then \(L_0=1-f_0\).
If \(\kappa>b_0\), only finitely many sender levels lie, with at most one tied level.
\end{proposition}

Once the prior is sufficiently concentrated, every receiver from level 2 onward chooses the more likely state regardless of the report.
Further concentration leaves receiver behavior unchanged.
It therefore also leaves the sender's incentives and the frequency of lies unchanged.
Receivers who ignore the report become more accurate as the prior concentrates.
Those who believe it continue to make a mistake whenever they encounter a lying sender.
Under independent matching, the probability of such an encounter is \(b_0L_0\).
This explains why the accuracy gap from PBNE persists even as the probability of the more likely state approaches one.

How much would it cost to deter the remaining lies?
Senders 1 and 2 expect to face only believers, so their gross gain from lying is one.
Every cost in the range we consider leaves them willing to lie.
A sender at level \(k\ge3\) expects some receivers to believe her and the rest to ignore her report.
Her gross gain from lying equals the share of believers she expects to face, \(g_k=b_0/F_{k-1}\).
This share decreases toward \(b_0\) as her perceived population expands, but exceeds \(b_0\) at every finite level.
Consequently, a cost at or below \(b_0\) leaves every positive-level sender lying.
A cost above \(b_0\) makes sufficiently sophisticated senders truthful.
Even a cost arbitrarily close to one cannot eliminate the lies of senders 1 and 2 or the mistakes of believers matched with them.

Appendix~\ref{app:concentrated} proves Proposition~\ref{prop:concentrated}.
As \(\tau\) increases, both the mass of senders who always lie, \(f_1+f_2\), and the share of receivers who always believe, \(b_0\), vanish, consistent with Proposition~\ref{prop:convergence}.

\paragraph{Does deterring lies improve receiver accuracy?}

Under the concentrated priors in Proposition~\ref{prop:concentrated}, every reduction in lying improves receiver accuracy.
Receivers who believe the report make fewer mistakes, while those who ignore it are unaffected.
At less concentrated priors, however, some receivers may expect deception and reverse the report.
These receivers make the correct decision precisely when the sender lies.

To see how the two effects interact, consider an increase in the normalized cost from \(\kappa_1\) to \(\kappa_2\) that leaves receiver shares unchanged.
Write \(L_i\) and \(A_i\) for the corresponding frequencies of false reports and correct decisions, respectively.
Equation~\eqref{eq:accuracy} gives
\[
 A_2-A_1=(b-s)(L_1-L_2).
\]
Each lie deterred helps a receiver who believes the report and hurts one who reverses it.
Whether receivers become more accurate therefore depends on which of these two groups is larger.

Consider a population with mean cognitive level \(\tau=2.2\) and raise the normalized cost of lying from \(0.10\) to \(0.60\).
We compare two priors while holding all other parameters fixed.

First, suppose \(p=0.10\).
Since \(p<\min\{f_0,f_1\}\), Proposition~\ref{prop:concentrated} applies.
Receivers 0 and 1 believe the report, while the remaining \(64.5\%\) of receivers always choose \(b\).
At the lower cost, every positive-level sender lies because \(\kappa_1=0.10<b_0\approx0.355\).
At the higher cost, only senders 1 and 2 lie because \(\kappa_2=0.60>g_3=160/281\).
The frequency of lies therefore falls from \(1-f_0\) to \(f_1+f_2\).
Every receiver who acts on the report benefits from the increase in honesty.

Now suppose \(p=1/2\).
Receivers 0 and 1 still believe the report, but the remaining \(64.5\%\) of receivers reverse it at both costs.
To see why, recall that senders 1 and 2 always lie.
Their combined population share is \(d=f_1+f_2>1/2\).
Receiver 2 perceives honesty \(h_2=1/(1+\tau)<1/2\), and every receiver at level \(k\ge3\) perceives honesty
\[
 h_k\le1-\frac{d}{F_{k-1}}<\frac12.
\]
Even if every sender from level 3 onward tells the truth, these receivers expect a lie to be more likely than a truthful report.

The higher cost now deters only sender 3.
Her gross gain from lying is \(G_3=39/281\), which lies strictly between the two costs.
The receiver balance through level 3 is already negative, since \(1+\tau-a_2-a_3<0\), and every subsequent receiver reverses the report.
All senders from level 4 onward therefore tell the truth at both costs.
The frequency of lies falls from \(f_1+f_2+f_3\) to \(f_1+f_2\).
This time, more receivers lose from the increase in honesty than gain from it.

\begin{table}[htbp]
\centering
\caption{The effect of higher lying costs on false reporting and receiver accuracy.}
\label{tab:accuracy-reversal}
\begin{tabular}{lrrrr}
\toprule
& \multicolumn{2}{c}{False reporting}
& \multicolumn{2}{c}{Receiver accuracy}\\
\cmidrule(lr){2-3}\cmidrule(lr){4-5}
Prior & \(\kappa=0.10\) & \(\kappa=0.60\)
      & \(\kappa=0.10\) & \(\kappa=0.60\)\\
\midrule
\(p=0.10\) & \(88.9\%\) & \(51.2\%\) & \(62.0\%\) & \(75.4\%\)\\
\(p=0.50\) & \(70.9\%\) & \(51.2\%\) & \(56.1\%\) & \(50.3\%\)\\
\bottomrule
\end{tabular}

\begin{minipage}{0.95\linewidth}
\small\textit{Notes:} The mean cognitive level is \(\tau=2.2\) throughout.
All positive-level players have strict best responses.
At each prior, receiver behavior remains unchanged across costs.
Values are rounded to one decimal place.
\end{minipage}
\end{table}

Table~\ref{tab:accuracy-reversal} summarizes the comparison.
The same cost increase reduces lying at both priors and brings the frequency of lies to exactly the same level.
Yet receiver accuracy rises by 13.4 percentage points at the unequal prior and falls by 5.7 percentage points at the balanced prior.
The direction of the change in accuracy depends entirely on how receivers respond to reports.
Those who ignore the report at the unequal prior reverse it at the balanced prior.
Making the sender more honest leaves these receivers unaffected in the first case and makes them worse off in the second.

\subsection{The level-k benchmark}\label{sec:levelk}
The level-k benchmark builds on the models of \citet{stahlWilson1995} and \citet{nagel1995}. Each positive level best responds to the immediately preceding opponent level. We retain the game, truthful and believing anchors, plans, tie rule, and independent matching, and allow any common distribution of levels.

Starting at level 0, sender plans repeat \(H,D,D,H\), and receiver plans repeat \(B,B,S,S\). These responses are strict for every maintained prior and \(0\le\kappa<1\): belief rewards a lie, reversal rewards truth, and a pure truthful or deceptive predecessor reveals how to decode the report.

Let \((w_k)_{k\ge0}\) be any fixed nonnegative level weights summing to one. False reporting and the share of believing receivers are
\begin{equation}\label{eq:levelk-general}
 L_{LK}=\sum_{j=0}^{\infty}(w_{4j+1}+w_{4j+2}),\qquad
 b_{LK}=\sum_{j=0}^{\infty}(w_{4j}+w_{4j+1}).
\end{equation}
A believing receiver chooses correctly after a truthful report, whereas a reversing receiver chooses correctly after a false report. Independent matching therefore gives
\[
 A_{LK}=(1-L_{LK})b_{LK}+L_{LK}(1-b_{LK}).
\]
Both outcomes depend only on the population masses in the four remainder classes of levels modulo 4. For any fixed distribution, they are independent of the prior and lying cost. Positive-cost PBNE outcomes instead depend on the prior, and CH outcomes can also respond to the lying cost.

For a direct comparison with Poisson CH, set \(w_k=f_k(\tau)=e^{-\tau}\tau^k/k!\). The sums become
\begin{equation}\label{eq:levelk}
 L_{LK}=\frac{1+e^{-\tau}(\sin\tau-\cos\tau)}2,\qquad
 A_{LK}=\frac{1+e^{-2\tau}\cos(2\tau)}2.
\end{equation}
Under Poisson aggregation, both level-k outcomes converge to \(1/2\) as \(\tau\to\infty\), agreeing with positive-cost PBNE only at \(p=1/2\). Changing \(\tau\) here only reweights fixed plans; under CH it also changes each level's perceived mixture. Appendix~\ref{app:levelk} proves the cycle and the aggregation formulas.

\section{Discussion and conclusion}\label{sec:discussion}

What do higher costs of lying accomplish?
In equilibrium, they leave senders worse off without making them more honest or helping receivers make better decisions.
Our level-k benchmark likewise predicts unchanged false reporting and receiver accuracy.
Yet the two models offer opposite explanations for why deterrence fails.
In equilibrium, receivers adjust exactly enough to offset the higher cost.
In level-k, nobody adjusts.

Cognitive hierarchy provides a third explanation for why lying costs can be ineffective.
Senders differ in how much they expect to gain from lying, and a cost increase may leave each of them on the same side of her threshold.
The same reasoning explains when deterrence succeeds.
A higher cost can make lying unprofitable for senders who expect only some receivers to believe them while leaving those who expect everyone to believe them willing to lie.

The difficulty with deterrence is that making some senders more honest can make lying more attractive to others.
How much this matters depends on how many senders anticipate the resulting change in receiver behavior.
Below \(\tau_\star\), which covers a wide range of empirical estimates of the mean cognitive level, the additional lies can never offset those deterred.
Within this range, the question is whether a higher cost reduces lying or simply makes senders pay more for the same lies.

How could we distinguish these explanations experimentally?
Consider two treatments that differ only in the cost of lying.
A reduction in false reporting distinguishes CH from both benchmarks.
If the frequency of lies remains unchanged, observing sender behavior alone may tell us little about the reasoning behind it.
Asking receivers how they would act after each possible report provides an additional test.

In particular, consider the difference between the probabilities of choosing \(a\) after reports \(a\) and \(b\).
This difference, \(\gamma_a+\gamma_b-1\), measures how much the sender can influence the receiver's choice by changing her report.
In every positive-cost PBNE, it rises one for one with the normalized cost of lying, even when the states are equally likely.
In level-k, it stays fixed.
In CH below \(\tau_\star\), unchanged false reporting implies that every sender level makes the same choice at both costs, so receiver responses also stay fixed.
Eliciting choices after both reports allows this comparison even when one report never occurs in equilibrium.
Despite these differences in receiver behavior, the sender's expected payoff falls by \((c_2-c_1)L\) in all three cases.

Suppose instead that the higher cost succeeds in deterring lies.
Whether receivers benefit depends on what they would have done with those lies.
A receiver who expects deception may correctly identify the state precisely because the sender lies to him.
Making that sender honest can turn a correct decision into a mistake.
As Table~\ref{tab:accuracy-reversal} shows, changing the prior alone can reverse the effect of successful deterrence on receiver accuracy.

The distinction between honesty and accuracy also matters when assessing how closely behavior resembles equilibrium.
Table~\ref{tab:convergence-example} illustrates a population in which receiver accuracy comes within three percentage points of its equilibrium value even though the frequency of lies exceeds its equilibrium value by nearly 36 percentage points.
About 91\% of receivers ignore the report and choose the more likely state.
Their success depends entirely on the prior, leaving considerable scope for differences in sender behavior to go unnoticed.

A higher cost of lying can therefore fail to improve receiver decisions for two quite different reasons.
It may fail to deter anyone from lying, or it may deter precisely the lies that help receivers choose correctly.
Evaluating the consequences of lying costs requires knowing both what senders report and how receivers use those reports.

\section*{Funding}
Philipp Külpmann acknowledges financial support from the National Research, Development and Innovation Office of Hungary (grant STARTING-24 150299).
The funding body had no role in the study design, analysis, interpretation of results, preparation of the manuscript, or decision to submit the article for publication.

\section*{Code availability}
The replication package contains the Python code, documentation, and reference outputs needed to reproduce the figure, tables, and supporting computational results.
It is publicly available on Zenodo at \url{https://doi.org/10.5281/zenodo.25831340}.

\section*{Declaration of generative AI and AI-assisted technologies in the manuscript preparation process}
During the preparation of this work, the authors used ChatGPT and Codex (OpenAI) to assist with drafting and editing, mathematical verification, numerical calculations, and Python and LaTeX programming.
The authors independently verified and revised all AI-generated suggestions, and take full responsibility for the content of the published article.

\section*{Acknowledgements}
We thank the participants of the Budapest Experimental and Behavioral Economics (BEBE) Seminar for their valuable feedback.

\bibliography{references}

\appendix \numberwithin{equation}{section}
\section{PBNE derivations}\label{app:pbne}
The gain from lying is the same in both states. This pins down the receiver's response even when several sender strategies support it.

For a behavioral sender strategy, let \(Q_a=p\alpha_a+(1-p)(1-\alpha_b)\) and \(Q_b=p(1-\alpha_a)+(1-p)\alpha_b\) be report probabilities. At a used report Bayes' rule gives
\begin{equation}\label{eq:pbne-bayes}
 \mu=\frac{p\alpha_a}{Q_a},\qquad
 \beta=\frac{p(1-\alpha_a)}{Q_b}.
\end{equation}
At an unused report, its posterior is unrestricted by Bayes' rule but must support the receiver's prescribed response. Choosing \(a\) instead of \(b\) has payoff gain \(\Delta_R(2\Pr(a\mid m)-1)\). Thus \(\gamma_a=1\) when \(\mu>1/2\), \(\gamma_a=0\) when \(\mu<1/2\), and any mixture when \(\mu=1/2\). Because \(\gamma_b\) is the probability of choosing \(b\), the corresponding conditions for \(\gamma_b\) reverse the inequalities in \(\beta\).

In state \(a\), lying changes the probability of a mistake from \(1-\gamma_a\) to \(\gamma_b\). In state \(b\), the change is from \(1-\gamma_b\) to \(\gamma_a\). For either type, truthful payoff minus false-report payoff is
\begin{equation}\label{eq:pbne-incentive}
 c-\Delta_S(\gamma_a+\gamma_b-1).
\end{equation}
A strict preference would reveal the state. If \(\gamma_a+\gamma_b-1<\kappa\), both types tell the truth and the receiver believes both reports, giving \(\gamma_a=\gamma_b=1\). If \(\gamma_a+\gamma_b-1>\kappa\), both types lie and the receiver reverses both reports, giving \(\gamma_a=\gamma_b=0\). Each response contradicts the inequality that led to it. Hence \(\gamma_a+\gamma_b-1=\kappa\). Since each type is indifferent, no constant or mixed plan can improve on either report.

\paragraph{Unequal priors.}
For \(0<\kappa<1\), each \(\gamma_j\ge\kappa>0\), so receiver optimality implies \(\mu\ge1/2\) and \(\beta\le1/2\), even off path. The prior is the report-probability-weighted average of on-path posteriors. If \(p<1/2\), some used report must bring the posterior below \(1/2\). Only report \(b\) can do so. Hence \(\gamma_b=1\), \(\gamma_a=\kappa\), and \(\mu=1/2\). On path, \(\mu=1/2\) is equivalent to \(p\alpha_a=(1-p)(1-\alpha_b)\). The same equality holds if report \(a\) is unused, since then both terms vanish. Setting \(t=\alpha_a\) gives \eqref{eq:pbne-unequal}. The on-path posterior \(\beta=p(1-t)/(1-2pt)<1/2\) and all probabilities are feasible. At \(t=0\), \(\gamma_a=\kappa\in(0,1)\) requires the unused-report posterior \(\mu=1/2\). 

The mass of lies in state \(b\) is \(pt\), exactly the mass of true reports in state \(a\). Adding the \(p(1-t)\) lies in state \(a\) gives \(L=p\) for every \(t\). The receiver can always choose \(b\) without sacrificing accuracy, so \(A=1-p\).

\paragraph{Equal priors.}
At \(p=1/2\), a strict posterior preference after one used report would require the opposite preference after the other to preserve the prior average. The receiver would then follow both reports with certainty, contradicting \(\kappa<1\). Thus every used report leaves the receiver indifferent. Bayes' rule, including the pooling endpoints, gives \(\alpha_a+\alpha_b=1\). The receiver constraint \(\gamma_a+\gamma_b=1+\kappa\) yields \eqref{eq:pbne-equal}. At pooling on \(a\) (\(t=1\)), \(\gamma_b=1\) only if \(v=\kappa\), allowing any unused-report \(\beta\le1/2\). Otherwise the receiver mixes there and \(\beta=1/2\). At pooling on \(b\) (\(t=0\)), \(\gamma_a=1\) only if \(v=1\), allowing any unused-report \(\mu\ge1/2\). Otherwise \(\mu=1/2\). Here \(L=A=1/2\). For either prior, substituting \(L=p\) and \(A=1-p\) into the payoffs gives \eqref{eq:pbne-outcomes}.

\paragraph{Zero cost.}
When \(\kappa=0\), the same separating-strategy contradictions imply \(\gamma_a+\gamma_b=1\). Put \(q=\gamma_a=1-\gamma_b\). The receiver chooses \(a\) with probability \(q\) after either report. If \(p<1/2\), at least one used report favors \(b\) strictly. Since the receiver uses the same mixture after both reports, \(q=0\). For \(b\) to be optimal after each report we need
\begin{equation}\label{eq:pbne-zero}
 p\alpha_a\le(1-p)(1-\alpha_b),\qquad
 p(1-\alpha_a)\le(1-p)\alpha_b.
\end{equation}
An unused report can have any posterior at most \(1/2\). Both pooling directions satisfy \eqref{eq:pbne-zero}. For \(p=1/2\), \(\alpha_a=t,\alpha_b=1-t\), \(t\in[0,1]\), and any \(q\in[0,1]\) is feasible. Used-report posteriors are \(1/2\). At an unused report the posterior must be at most \(1/2\) if \(q=0\), exactly \(1/2\) if \(0<q<1\), and at least \(1/2\) if \(q=1\). These conditions are necessary by receiver optimality and sufficient because both sender types are indifferent in \eqref{eq:pbne-incentive}. At \(p<1/2\), receiver accuracy is \(1-p\) and \(L=p(1-\alpha_a)+(1-p)(1-\alpha_b)\) spans \([p,1-p]\). The two inequalities in \eqref{eq:pbne-zero} give the lower and upper bounds, respectively. Mixing the two pooling plans attains every intermediate value. At \(p=1/2\), \(L=A=1/2\).

\section{CH posteriors and the weighted response rule}\label{app:recursion}
Level 0 tells the truth in both states. Suppose every lower sender level has the same truth probability in both states. We show that this symmetry passes to the next level, so a receiver needs only the average honesty of the senders he expects to face.

At receiver level \(k\ge1\), the lower-level sender's probability of literal truth in either state is \(h_k\) in \eqref{eq:hG}. Conditional on observing report \(a\) or \(b\), respectively, the posterior probability of state \(a\) is
\begin{equation}\label{eq:ch-posteriors}
 \mu_k=\frac{ph_k}{ph_k+(1-p)(1-h_k)},\qquad
 \beta_k=\frac{p(1-h_k)}{p(1-h_k)+(1-p)h_k}.
\end{equation}
The truthful level-0 sender gives both reports positive probability. A believer is correct whenever the sender tells the truth, a reverser whenever she lies, and a receiver who ignores the report whenever his chosen state occurs. Thus \(B,S,C_a,C_b\) yield success probabilities \(h_k,1-h_k,p,1-p\). Belief beats the better constant plan when \(h_k>1-p\), and reversal beats it when \(h_k<p\). At equality the corresponding plans tie. Since both reports occur, maximizing over plans also gives a best response after each report in \eqref{eq:ch-posteriors}.

Against receiver \(\ell\), the sender gains \(c-\Delta_S z_\ell\) by switching from a lie to the truth in either state. Averaging over the receivers that sender \(k\) expects to face gives \(\Delta_S(\kappa-G_k)\).
Since the sign is the same for both sender types, either \(H\) or \(D\) dominates both constant-message plans whenever the sign is strict. At equality each type is indifferent, so all four complete plans tie. Their uniform mixture lies with probability \(1/2\) in each state. This closes the induction and proves Lemma~\ref{lem:response}.

For computation, \(X_j\) tracks truthful reports through level \(j\), and \(Q_j\) tracks the net incentive of sender \(j+1\) to lie. To obtain these totals, cancel the common factor \(e^{-\tau}\) and define \(X_j=\sum_{i=0}^j a_i\alpha_i\), \(Y_j=\sum_{i=0}^j a_i z_i\), and \(Q_j=Y_j-\kappa P_j\), starting with \(X_0=Y_0=1\). A receiver at level \(k\) believes if \(X_{k-1}>(1-p)P_{k-1}\), reverses if \(X_{k-1}<pP_{k-1}\), and otherwise chooses the favored constant action, with the tie rule at equality. A sender lies if \(Q_{k-1}>0\), tells the truth if \(Q_{k-1}<0\), and mixes at zero. Update by
\[
 X_k=X_{k-1}+a_k\alpha_k,\qquad
 Q_k=Q_{k-1}+a_k(z_k-\kappa).
\]
Both players use the totals through \(k-1\) before either total is updated. A change in sender \(k\)'s report can therefore affect receiver \(k+1\) and, through him, sender \(k+2\). A run of believers raises the sender balance when \(\kappa<1\), while a run of reversers or constant-action receivers lowers it for \(\kappa>0\).

Truncating the population at level \(K\) preserves the relative weights of all lower levels, so it leaves their decisions unchanged. Let \(\epsilon=\Pr\{N>K\}\) for \(N\sim\mathrm{Poisson}(\tau)\). Let \(L_K,A_K\) denote outcomes conditional on both draws being at most \(K\). Only an omitted sender can change the reporting rate, so \(|L-L_K|\le\epsilon\). Under independent matching, the probability that at least one role's level is omitted is \(1-(1-\epsilon)^2\), so \(|A-A_K|\le1-(1-\epsilon)^2\). Payoff errors are at most \(\Delta_R[1-(1-\epsilon)^2]\) and \(\Delta_S[1-(1-\epsilon)^2]+c\epsilon\), respectively.

\section{Proof of sharp cost monotonicity}\label{app:cost} 
Compare \(0<\kappa_L<\kappa_H<1\). We compare the initial fall in lying with the largest possible increase at later levels. We use \(a_k=\tau^k/k!\) and \(P_k=\sum_{i=0}^k a_i\), dropping the common factor \(e^{-\tau}\) from both sides of each comparison.

Suppose the first sender who behaves differently is at level \(j\ge3\). Receivers through level \(j\) face the same senders at both costs. Thus \(G_j\) and \(G_{j+1}\) are unchanged. Sender \(j\) lies less often at the higher cost, and sender \(j+1\) cannot lie more often. Since lying probabilities are \(0,1/2,1\), the initial reduction is at least \(a_j/2\). This allows a tie at either cost. Earlier senders play pure plans because a common threshold cannot equal both costs.

Even if every sender from \(j+2\) onward switched from truth to lying, the increase relative to the mass of level \(j\) could be at most
\[
 R_j(\tau)=\sum_{k\ge j+2}\frac{a_k}{a_j}.
\]
Each term \(a_{j+r}/a_j=\tau^r/[(j+1)\cdots(j+r)]\) increases with \(\tau\) and decreases with \(j\). Thus \(R_j<1/2\) suffices for a strict fall in reporting. When this bound is too large, we use the response rules to delay the first possible offset. A sender who already lies for sure at the lower cost, or tells the truth for sure at the higher cost, cannot add any lies.

\subsection{Small sophistication and irreversible truth}
For \(0<\tau\le12/5\),
\[
 R_j\le R_3\le\frac{\tau^2/20}{1-\tau/6}\le\frac{12}{25}<\frac12.
\]
The first term is \(a_5/a_3\); all subsequent ratios are at most \(\tau/6\). This proves the result on this range.

For larger \(\tau\), we first set aside priors at which receivers from level 2 onward ignore or reverse the report. Suppose \(12/5\le\tau\le \tau_\star\) and \(p\le d=f_1+f_2\). Permanent lying at sender levels 1--2 gives, for every receiver \(k\ge3\),
\[
 h_k\le1-\frac d{F_{k-1}}<1-d\le1-p.
\]
Receiver 2 also cannot believe because \(h_2<1/2\le1-p\). Thus \(z_k\le0\) for every receiver after level 1, at either cost and on every continuation. At the first difference, the higher-cost sender is truthful or tied, so her surplus is nonpositive. Every following increment \(a_k(z_k-\kappa_H)\) is strictly negative. All subsequent higher-cost senders are truthful, and no offset can occur. This argument applies to all three remaining sophistication ranges.

\subsection{Larger mean cognitive levels}
It remains to consider \(12/5\le\tau\le \tau_\star\) and \(p>d\).
For a first difference at any level other than 5, the online appendix shows that the largest possible increase at later levels is strictly smaller than \(a_j/2\), in unnormalized weights.
If the first difference is at level 5, senders 6--8 already lie at the lower cost.
Only senders from level 9 onward can offset the initial reduction.

The ratio of their combined mass to the mass of level 5 is
\[
 \frac{1-F_8}{f_5}=\frac{e^\tau-P_8}{a_5}
 =\sum_{k\ge9}\frac{5!}{k!}\tau^{k-5}.
\]
It increases continuously from zero to infinity.
It therefore equals \(1/2\) at exactly one positive mean, \(\tau_\star\) in \eqref{eq:frontier}.
False reporting falls strictly whenever sender behavior changes below this cutoff and cannot rise at the cutoff.

\subsection{Tightness of the cost-monotonicity bound}\label{app:sharpness}
Let \(p=0.431\), \(\kappa_L=0.001\), \(V=P_1-a_2-a_3+a_4\), and \(\kappa_T=V/P_4\).
Throughout \(\tau\in[5.269,5.27]\), \(0.001<\kappa_T<0.002\).
Receivers 2--3 reverse and receivers 4--5 believe.
Thus \(G_5=V/P_4\), so sender 5 lies at the lower cost and mixes at the higher cost. At either cost, \(h_6\ge(1+a_3+a_4)/P_5>1/2\), so receiver 6 cannot reverse.
Even if receiver 7 reverses, for \(k=6,7,8\) we have
\[
 G_k\ge\frac{V+a_5-a_7}{P_7}>\kappa_T.
\]
Hence senders 6--8 lie at both costs.

At the lower cost, receiver 6 ignores the report and receivers 7--8
reverse. Consequently,
\[
 Y_8=V+a_5-a_7-a_8<-3.
\]
Even if every subsequent sender tells the truth, perceived honesty
at every receiver level \(k\ge9\) satisfies
\[
 h_k\le1-(a_1+a_2+a_5+a_6+a_7+a_8)e^{-\tau}<0.39<p.
\]
Receivers therefore continue reversing, and all senders from level 9
onward tell the truth.

At the higher cost, sender 5's additional honesty makes receiver 6
believe. Even if every subsequent receiver reverses, the gain from
lying satisfies, for every \(k\ge7\),
\[
 G_k\ge
 \frac{V+a_5+a_6-(e^\tau-P_6)}{e^\tau}
 >0.04>\kappa_T.
\]
Thus all senders from level 6 onward lie.

The higher cost eliminates half the lies at level 5 and induces lying
at every level from 9 onward. Hence
\[
 L_T-L_L=1-F_8-\frac{f_5}{2}.
\]
By \eqref{eq:frontier}, this difference is zero at \(\tau_\star\) and
strictly positive immediately above it, proving sharpness.

All numerical inequalities follow by bounding each \(a_k\) at the interval endpoints and using
\begin{equation}\label{eq:exp-certificate}
 P_N(t)<e^t<P_N(t)+\frac{a_{N+1}(t)}{1-t/(N+2)}
 \qquad(0<t<N+2).
\end{equation}
With \(N=30\), the same bounds give \(5.26958<\tau_\star<5.26959\).

The online appendix also gives an example with strict best responses at every positive level in which raising the cost increases false reporting from \(14.9\%\) to \(31.6\%\).

\section{Proof of cost responsiveness}\label{app:responsive}
By Theorem~\ref{thm:cost}, it suffices to find one sender whose action changes with the cost. The dividing point \(r=1+\sqrt3\) is where a reversing receiver 2 exactly offsets the two believers in sender 3's calculation, \(P_1-a_2=0\).
Below \(r\) we look for the first receiver who departs from belief.
At and above \(r\), receiver 2's response determines whether we need to look beyond sender 3.

\paragraph{Below \(r=1+\sqrt3\).}
If \(p\ge1-f_0\), the level-0 sender alone gives \(h_k\ge1/P_{k-1}>f_0\ge1-p\) at every finite receiver level \(k\ge1\). Every receiver believes and every positive-level sender lies. Thus \(L=1-f_0\) at every cost. If \(p<1-f_0\), the honesty share \(1/P_{k-1}\) falls toward \(f_0<1-p\) as long as all positive-level senders lie. The first receiver who no longer believes with certainty is
\[
 m=\min\{k\ge2:P_{k-1}\ge1/(1-p)\}.
\]
Earlier receivers believe, so senders 1 through \(m\) lie at every admissible cost. Receiver \(m\)'s cost-independent balance \(z_m<1\) gives sender \(m+1\) the threshold
\[
 g=\frac{P_{m-1}+a_mz_m}{P_m}\in(0,1).
\]
Even full reversal at \(m\) cannot outweigh the earlier believers. For \(m=2\), \(a_2<P_1\) follows from \(\tau<r\). For \(m\ge3\), \(a_m<a_{m-1}\) because \(\tau<r<3\).
Choose $0<\kappa_L<g<\kappa_H<1$.
Sender $m+1$ switches from lying to truth, so Theorem~\ref{thm:cost} gives a strict fall in $L$.

\paragraph{At \(r\le\tau\le5\), \(p>h_2\).}
Receiver 2 reverses and \(P_1-a_2\le0\), so sender 3 is truthful at every positive cost. Consider the baseline where only senders 1--2 lie. As truthful senders enter, perceived honesty rises. A receiver can move from reversal to a constant action and then to belief. Solving \(1-d/F_{k-1}=p\) and \(1-d/F_{k-1}=1-p\) for the cumulative mass gives the two thresholds in \eqref{eq:Zbar}. Thus for \(k\ge3\),
\[
 \overline h_k=1-d/F_{k-1},\qquad
 \overline z_k=-1+H\left(F_{k-1}-\frac d{1-p}\right)
                  +H\left(F_{k-1}-\frac d p\right).
\]
Each threshold crossed adds one to the receiver balance, with half the increment at equality. When \(p=1/2\), both thresholds coincide and a tie gives balance zero. Weighting by \(f_k\) and including \(z_0=z_1=1,z_2=-1\) gives \(\overline Z\) in \eqref{eq:Zbar}.

Let \(\overline Y_n=\sum_{k=0}^n f_k\overline z_k\). Since \(\overline z_k\) is nondecreasing from level 3 onward, the running sum can fall and then rise, but it cannot have an interior peak. Its supremum for \(n\ge2\) is therefore the larger of \(\overline Y_2\le0\) and its limit \(\overline Z\). If \(\overline Z\le0\), every sum through \(n\ge2\) is nonpositive. Induction sustains truthful senders from 3 onward at every positive cost, proving \(L=d\), including \(\overline Z=0\).

Conversely, if \(\overline Z>0\), some finite \(\overline Y_n>0\).
Choose \(0<\kappa<\overline Y_n/F_n\).
If senders 3 through \(n\) all tell the truth, sender \(n+1\) strictly prefers to lie.
Either way, someone beyond level 2 lies with positive probability, so \(L>d\).
A cost above \(1-2f_2\) sustains the baseline, since the fixed reversing receiver 2 implies
\[
 G_k\le1-2f_2/F_{k-1}<1-2f_2\qquad(k\ge3).
\]
This constructs the required strict comparison.

\paragraph{At \(r\le\tau\le5\), \(p\le h_2\).}
If \(p<h_2\), receiver 2 chooses the constant action and \(G_3=P_1/P_2\in(0,1)\). A cost below this threshold makes sender 3 lie, whereas any cost above \(1-f_2\) sustains truth from 3 onward because receiver 2 alone lowers each later sender's gain by at least \(f_2\). If \(p=h_2\), receiver 2 mixes reversal and the constant action, so
\[
 G_3=\frac{1+\tau-\tau^2/4}{P_2}.
\]
This threshold is positive below \(q_0=2+2\sqrt2\), and the same comparison works with deficit \(3f_2/2\).

For \(q_0\le\tau\le5\), sender 3 always tells the truth. We show that sender 9 would want to lie at a sufficiently low cost if senders 3--8 all told the truth. Receiver 3 reverses, since \(1/P_2<h_2=p\). Receiver 4's honesty exceeds \(p\), because
\[
 P_1(1+a_3)-P_3=\tau^2(\tau^2-3)/6>0.
\]
Since honesty rises along this path, receivers 5--6 also have \(h_k>p\).
The online appendix shows by concavity on \([4,5]\) that \(M=(a_1+a_2)P_1-P_5\ge163/12\).
Hence \(h_6=1-(a_1+a_2)/P_5<1-p\).
Thus, receivers 4--6 all ignore the report. Define
\[
 N=P_6-(a_1+a_2)P_1,\qquad Q=P_1-a_2/2-a_3+a_7+a_8.
\]
Both polynomials have positive coefficients in \(u=\tau-24/5\), with constant terms \(112109/78125\) and \(3350843/13671875\), respectively. Thus, \(N,Q>0\) on \([q_0,5]\). The replication package gives the coefficient calculations.

On this path \(N>0\) is equivalent to \(1-(a_1+a_2)/P_6>1-p\). Thus receiver 7 believes, as does receiver 8 if sender 7 tells the truth. Their combined weight brings the balance through level 8 to \(Q>0\). At a cost below \(Q/P_8\), either an earlier sender has already departed from the baseline or sender 9 lies, so \(L>d\). At a cost above \(1-3f_2/2\), receiver 2's balance of \(-1/2\) keeps every sender from 3 onward truthful, giving \(L=d\).

\paragraph{The initial plateau.}
A particular cost increase can leave every sender's choice unchanged even when a larger one would deter lying. If \(p\le f_0\), every finite receiver has \(h_k\ge f_0/F_{k-1}>p\), so reversal is impossible. Receiver levels 0--1 believe, and every later receiver has \(z_k\ge0\). Thus, for every sender \(k\ge3\),
\[
 G_k\ge(f_0+f_1)/F_{k-1}>f_0+f_1.
\]
All positive-level senders strictly lie when \(0<\kappa\le f_0+f_1\), proving \eqref{eq:plateau}, including its upper endpoint.

\section{Proof of uniform convergence and quantitative bound}\label{app:convergence}
To prove Proposition~\ref{prop:convergence}, fix \(0<\eta<1/2\). We show that
\begin{equation}\label{eq:uniform}
 \lim_{\tau\to\infty}\sup_{\substack{0<p\le1/2\\\eta\le\kappa\le1-\eta}}
 \max\{|L-p|,|A-(1-p)|\}=0.
\end{equation}
The level that carries the most weight changes with \(\tau\). We therefore index the population by cumulative mass. On this scale each level occupies a shrinking interval, and we can study how the two players' responses change the running totals of lies and receiver actions.

\subsection{Cumulative mass and limiting responses}
At \(t_k=F_k\) we have included all players through level \(k\). Write \(\mathcal L_k=\sum_{i\le k}f_i\ell_i\), \(Z_k=\sum_{i\le k}f_i z_i\), and let \(B_k,S_k\) be cumulative believing and reversing shares. Interpolate \((\mathcal L,Z,B,S)\) linearly between the knots \(t_k\), using \((0,t,t,0)\) on the anchor interval \([0,f_0]\) and the absolutely convergent sums at \(t=1\). Every coordinate is bounded and 1-Lipschitz. On \([t_{k-1},t_k]\), the slopes of \(\mathcal L\) and \(Z\) are \(\ell_k\) and \(z_k\). The left endpoint contains exactly the lower levels to which level \(k\) responds.

The largest cell mass \(\delta_\tau=\max_k f_k\) tends to zero. The reason is that many levels near the mode have comparable mass. Let \(m=\lfloor\tau\rfloor\ge1\), \(n=\lfloor\sqrt m\rfloor\). The modal mass is \(f_m\), and for \(0\le r\le n\),
\[
 \frac{f_{m+r}}{f_m}\ge\left(\frac m{m+n}\right)^r
 \ge e^{-n^2/m}\ge e^{-1}.
\]
Summation gives \(\delta_\tau\le e/(n+1)\to0\).

\subsection{The potential and receiver accuracy}
At \(\mathcal L=pt\) the receiver is indifferent between believing and choosing \(b\). At \(Z=\kappa t\) the sender is indifferent between lying and telling the truth. We combine departures from these two equalities so that the effect of one player's response offsets the other's. For \(x_+=\max\{x,0\}\), define
\begin{equation}\label{eq:potential}
 \mathcal V=\kappa(\mathcal L-pt)+(pt-\mathcal L)_++(\mathcal L-(1-p)t)_+
 +(Z-\kappa t)_+-p(Z-\kappa t).
\end{equation}
The first two terms equal \((1-\kappa)(pt-\mathcal L)_++\kappa(\mathcal L-pt)_+\) and the last two equal \((1-p)(Z-\kappa t)_++p(\kappa t-Z)_+\). Therefore
\[
 \mathcal V\ge\min\{\kappa,1-\kappa\}|\mathcal L-pt|\ge0.
\]

By \eqref{eq:accuracy},
\begin{equation}\label{eq:accuracy-gap}
 A-(1-p)=b(p-L)+s[L-(1-p)].
\end{equation}
Appendix~\ref{app:quantitative} uses \eqref{eq:potential} and \eqref{eq:accuracy-gap} to prove \eqref{eq:quantitative} directly for the discrete hierarchy.
Since \(\delta=\delta_\tau\to0\), we have \(E_\delta\to0\). On the cost interval in
\eqref{eq:uniform}, \(m_\kappa\ge\eta\), so both errors vanish uniformly. This proves Proposition~\ref{prop:convergence}.

For fixed \(0<p<1/2\) and \(0<\kappa<1\), \eqref{eq:potential} and the bound in Appendix~\ref{app:quantitative} give 
\[
 p|Z(1)-\kappa|\le\mathcal V(1)\le E_\delta.
\]
By \eqref{eq:accuracy-gap}, \(s\to0\) since \(L\to p\),
\(A\to1-p\) and \(L-(1-p)\to2p-1<0\).
Hence \(b=Z(1)+s\to\kappa\) and \(C\to1-\kappa\).
In either state the probability of truth is \(1-L\to1-p\),
giving the PBNE in \eqref{eq:pbne-unequal} with \(t=1-p\).

\subsection{Why the cost qualification matters}
As \(\kappa\) approaches one, even a vanishing share of reversers can make lying too costly. To see this, fix an admissible prior and let \(\kappa_\tau=1-f_2(\tau)\). For sufficiently large \(\tau\), receiver 2 reverses because \(h_2<p\). For every \(k\ge3\), even if all other receivers believe,
\[
 G_k\le1-2f_2/F_{k-1}<1-2f_2<\kappa_\tau.
\]
All senders from 3 onward tell the truth, so \(L=f_1+f_2\to0\). Also \(h_3=1/P_2<p\), while \(h_4=(1+a_3)/P_3\to1>1-p\). Honesty then increases with truthful senders. Only receivers 2--3 reverse and all receivers from 4 onward believe. With \(s=f_2+f_3\),
\[
 A=1-L-s+2Ls\longrightarrow1.
\]
Thus neither outcome converges uniformly over the entire positive cost interval, even at a fixed positive prior.

\subsection{A conservative bound at finite sophistication}\label{app:quantitative}
At finite \(\tau\), each level responds to the population before its own mass is added. A level can therefore carry the population past a threshold before the next level responds. We bound how much these crossings can raise the potential. Put \(\delta=\max_k f_k\), \(m_\kappa=\min\{\kappa,1-\kappa\}\). If \(\delta<1/64\), let
\[
 E_\delta=\sqrt{\delta[1281+512\log_2(1/\delta)]}.
\]
Then, including every finite-level tie,
\begin{equation}\label{eq:quantitative}
 |L-p|\le E_\delta/m_\kappa,\qquad
 |A-(1-p)|\le2E_\delta/m_\kappa+\delta.
\end{equation}
These bounds vanish uniformly on the interior cost intervals in \eqref{eq:uniform}. The bound can exceed one at finite \(\tau\).

The proof is provided in the online appendix.
It also establishes that $\mathcal V(1)\le E_\delta$, which we use to derive the limiting receiver strategies.

\section{Proof of the concentrated-prior outcome}\label{app:concentrated}
Fix \(\tau>0\), \(0<\kappa<1\), and \(0<p\le\min\{f_0,f_1\}\). To ignore both reports, a receiver must see enough truth to rule out reversal and enough lying to rule out belief. The truthful sender 0 supplies the first bound and the lying sender 1 supplies the second. For every receiver \(k\ge2\),
\[
 h_k\ge f_0/F_{k-1}>p,\qquad
 1-h_k\ge f_1/F_{k-1}>p.
\]
The strict inequalities hold even at the stated prior boundary, because \(F_{k-1}<1\) at every finite level. Thus every receiver from 2 onward strictly chooses \(C_b\), while receivers 0--1 believe.

Only the two believers change their action with the report. Their conditional share among the receivers faced by sender \(k\ge3\) is therefore her gross gain from lying, \(g_k=(f_0+f_1)/F_{k-1}\). The response rule proves the formula for \(L_0\), including half-lying at equality. The sequence \(g_k\) strictly decreases to \(b_0=f_0+f_1\) and stays strictly above it at every finite level. Therefore costs at or below \(b_0\) make every positive sender lie, while costs above it permit only finitely many lying levels and at most one tied level.

Independent matching gives believing share \(b_0\), no reversers, and constant-action share \(1-b_0\). Equation~\eqref{eq:accuracy} becomes
\[
 A=(1-L_0)b_0+(1-p)(1-b_0)=1-p+b_0(p-L_0).
\]
The term \(b_0(p-L_0)\) is the change in accuracy from letting the believers follow the report instead of always choosing \(b\). They make mistakes at rate \(L_0\) instead of \(p\). Since \(L_0\) is independent of \(p\) on this region and \(L_0\ge f_1+f_2>0\), its reporting limit is positive and its accuracy limit is strictly below one. Subtracting the PBNE outcomes gives the stated gaps and completes Proposition~\ref{prop:concentrated}.

\section{Level-k induction and aggregation}\label{app:levelk}
The level-0 plans are \(H,B\). For \(\kappa<1\), the sender strictly prefers \(D\) against belief and \(H\) against reversal. The receiver strictly prefers \(B\) against truth and \(S\) against deception. Constant plans never beat these responses because both states have positive prior probability. Under the immediate-predecessor rule, the receiver one level above a sender learns how to decode her plan. The sender two levels above then chooses the opposite plan. Thus both roles switch plans after two levels and repeat after four. The anchors give the four-level sender cycle \(H,D,D,H\) and receiver cycle \(B,B,S,S\), with no ties and no dependence on \(p\) or \(\kappa\) in the maintained range.

Senders lie at levels \(4j+1,4j+2\), and receivers believe at \(4j,4j+1\). Summing the corresponding weights for any common level distribution gives \eqref{eq:levelk-general}. Independent matching gives \(A_{LK}=(1-L_{LK})b_{LK}+L_{LK}(1-b_{LK})\). Thus the outcome invariance holds for every fixed distribution of levels.

For Poisson weights, the sums separate powers of \(\tau\) by their remainder modulo four. For example, \(\cosh\tau\) contains all even powers, while \(\cos\tau\) changes the sign of those with remainder two. Adding and subtracting the series gives
\[
\begin{aligned}
 \sum_{j\ge0}\frac{\tau^{4j}}{(4j)!}&=\frac{\cosh\tau+\cos\tau}{2},\\
 \sum_{j\ge0}\frac{\tau^{4j+1}}{(4j+1)!}&=\frac{\sinh\tau+\sin\tau}{2},\\
 \sum_{j\ge0}\frac{\tau^{4j+2}}{(4j+2)!}&=\frac{\cosh\tau-\cos\tau}{2}.
\end{aligned}
\]
For lying, add the last two series. For belief, add the first two. Multiplying each sum by \(e^{-\tau}\) gives \(L_{LK}\) in \eqref{eq:levelk} and \(b_{LK}=[1+e^{-\tau}(\cos\tau+\sin\tau)]/2\). Substituting in the matching formula gives \(A_{LK}\) in \eqref{eq:levelk}. The corresponding payoffs are \(\Delta_R A_{LK}\) and \(\Delta_S(1-A_{LK})-cL_{LK}\).

\end{document}